# Orientational disorder of local polarization tracks piezoelectricity in $(K,Na)NbO_3$-based lead-free ceramics

Huajie Luo[1,4,5], Yonghao Yao[2], Wenpeng Gao[1], Joerg C. Neuefeind[3], Christoph Kirchlechner[4], Xufei Fang[4], Kaustuv Datta[6,*], Hui Liu[2,*]

[1] School of Materials Science and Engineering & Key Laboratory of Advanced Materials and Devices for Post-Moore Chips, Ministry of Education, University of Science and Technology Beijing, Beijing 100083, China

[2] Beijing Advanced Innovation Center for Materials Genome Engineering, School of Advanced Materials Innovation, University of Science and Technology Beijing, Beijing 100083, China

[3] Neutron Scattering Division, Oak Ridge National Laboratory, Oak Ridge, Tennessee 37831, USA

[4] Institute for Applied Materials, Karlsruhe Institute of Technology, Karlsruhe 76131, Germany

[5] Guangdong Provincial Key Laboratory of Manufacturing Equipment Digitization, Guangdong HUST Industrial Technology Research Institute, Dongguan 523808, China

[6] Institute Quantum Phenomena in Novel Materials, Helmholtz-Zentrum Berlin für Materialien und Energie, Hahn-Meitner-Platz 1, 14109 Berlin, Germany

[*] Corresponding authors: kaustuv.datta@helmholtz-berlin.de; huiliu@ustb.edu.cn

## Abstract

Potassium sodium niobate [$(K,Na)NbO_3$, KNN]-based ceramics are leading lead-free piezoelectrics, yet it is still debated why chemically modified compositions with nearly the same average structure differ so strongly in piezoelectric response. Here we follow the local polar structure across three compositions with increasing piezoelectric coefficient: $KNbO_3$ (KN, $d_{33} \approx 47$ pC/N), $K_{0.5}Na_{0.5}NbO_3$ (KNN, $\approx 120$ pC/N) and $K_{0.48}Na_{0.52}Nb_{0.955}Sb_{0.045}O_3$ (KNNS, $\approx 400$ pC/N). Synchrotron X-ray and neutron diffraction show that all three can be refined with the same orthorhombic $Bmm2$ model. Electron microscopy, in contrast, reveals a progression from ~200 nm stripe domains in KN to fragmented nanodomains in KNNS, and atomic-resolution HAADF-STEM shows that projected A-site displacements become less coherent. Neutron total scattering combined with reverse Monte Carlo (RMC) modelling shows that the orientational disorder parameter $\xi$ of the unit-cell polarization rises from 0.49 (KN) to 0.54 (KNN) and 0.87 (KNNS), in the same order as $d_{33}$. A-site displacements are strongly disordered in all three compositions, whereas the increase in KNNS is driven mainly by a broadening of the Nb off-centring directions at an almost unchanged off-centring magnitude. Extending earlier work that included KNN and KNNS, these results add the KN end-member and a site-resolved view, and they support orientational disorder of local polarization, in particular on the B-site, as a structural descriptor of piezoelectric performance in KNN-based ceramics.

# 1. Introduction

The physical properties of functional materials are governed by their atomic arrangements[1]. The periodic arrangement of atoms in crystals underlies many fundamental phenomena, including lattice vibrations, electronic band structure and phonon-mediated superconductivity[2]. Real materials, however, almost always contain some degree of disorder, and local deviations from the ideal lattice, often on the nanometre scale, can change material properties markedly[3–6]. Deliberately introducing disorder has therefore become an effective strategy for tuning the properties of many materials[7–9]. Quantifying local disorder and relating it to functional properties remain challenging, but both are essential for understanding and designing complex functional materials such as ferroelectrics[10,11].

Concerns about the toxicity of lead have driven extensive efforts to develop lead-free piezoceramics[12]. $(K,Na)NbO_3$ (KNN)-based materials combine a high piezoelectric response with a high Curie temperature, which makes them one of the most promising lead-free families[13–15]. High-performance piezoceramics are generally found near a morphotropic phase boundary (MPB) or a polymorphic phase boundary (PPB), where two or more ferroelectric phases, such as rhombohedral (R), orthorhombic (O) and tetragonal (T) phases, coexist[16,17]. Near such boundaries the free-energy landscape is flattened, so that the polarization can rotate easily between orientations; this facilitates field-induced phase transitions and polarization reorientation[18,19]. However, KNN-based compositions with very different piezoelectric performance can have similar average structures, which indicates that factors beyond the average structure also play a role[20,21]. Chemical modification can induce local lattice distortions, polar nanoregions and chemical heterogeneity, which may be key to further enhancing the piezoelectric response[8,21,22]. The local structure is therefore likely to be more closely linked to piezoelectric performance than the average structure.

Total scattering combined with pair distribution function (PDF) analysis and reverse Monte Carlo (RMC) modelling has become a powerful approach for resolving such local structures[23–27]. For example, neutron total scattering and RMC modelling revealed two distinct $Bi^{3+}$ displacement populations and a markedly different $Na^+$ displacement distribution in $Bi_{0.5}Na_{0.5}TiO_3$[28]. In $PbTiO_3$, analysis of temperature-dependent correlations of cation displacements showed that the ferroelectric–paraelectric transition arises from a stochastic polarization instability driven by progressive dipole misalignment, rather than from the disappearance of local dipoles[29]. In relaxor-based $Pb(Mg_{1/3}Nb_{2/3})O_3$–$PbTiO_3$, competition between local polar order and disorder, quantified by the orientational order of local displacements, was linked to high piezoelectricity[6]. More recently, a fluctuating local polarization ($P_{\mathrm{FL}}$) descriptor, derived from A- and B-site polar displacements in RMC models, was shown to correlate with $d_{33}$ across 16 Pb-based and Pb-free perovskites, including KNN and Sb-modified KNN[30]. That study attributed the performance gap between lead-based and lead-free systems mainly to the smaller A-site displacements in the latter, compared with the large displacements sustained by the $6s^2$ lone pair of $Pb^{2+}$ in lead-based systems[30]. Tuning local polar configurations has also been used to optimize the field-induced polarization response, and thereby the energy-storage performance, of relaxor ferroelectrics[31–33].

Several local-structure studies are available for KNN itself. Combined neutron and X-ray total scattering with EXAFS showed that Na is strongly off-centred in $AO_{12}$ cages whose size is set by the larger K ions, and that these Na displacements promote off-centring of the neighbouring Nb[34]. Resonant X-ray PDF analysis linked the piezoelectric response of $K_xNa_{1-x}NbO_3$ to local structural fluctuations that peak near Na/K ≈ 1[35], and neutron PDF analysis showed that the local structure of $K_{0.5}Na_{0.5}NbO_3$ remains monoclinic over a wide temperature range in which the average structure changes[36]. Atomic-resolution scanning transmission electron microscopy (STEM) of multi-element-doped KNN related high $d_{33}$ to nanoscale heterostructures with low-angle polar vectors[22]. What is still missing is a site-resolved comparison along a composition series, from the ordered end-member $KNbO_3$ to a high-performance composition, in which local displacements, domain structure and piezoelectric response are followed with the same methods.

Here we compare $KNbO_3$ (KN), $K_{0.5}Na_{0.5}NbO_3$ (KNN) and $K_{0.48}Na_{0.52}Nb_{0.955}Sb_{0.045}O_3$ (KNNS). Their small-signal $d_{33}$ increases from ~47 pC/N (KN) to ~120 pC/N (KNN) and ~400 pC/N (KNNS). We combine synchrotron X-ray and neutron diffraction, transmission electron microscopy (TEM) and atomic-resolution high-angle annular dark-field (HAADF) STEM with neutron total scattering and RMC modelling[37–39]. All three compositions share the same average orthorhombic structural model, yet the orientational disorder of the local polarization, quantified by a disorder parameter $\xi$, increases in the same order as $d_{33}$. Resolving the A- and B-site contributions shows that the step to high $d_{33}$ in KNNS is associated mainly with orientational disorder of the Nb off-centring.

## 2. Results and Discussion

### *2.1 Average structure and electromechanical response*

All three ceramics contain 1 wt% $MnO_2$ (≈ 2 mol% Mn per formula unit), added to aid densification. Because Mn acts as an acceptor, it can also influence domain-wall mobility and hysteresis; it is not included in the structural models below. Within the detection limit of synchrotron X-ray diffraction (SXRD), all three ceramics are single-phase perovskites (Fig. S1). The diffraction profiles nevertheless change with composition. In KN, the pseudocubic $(220)_{pc}$, $(222)_{pc}$ and $(400)_{pc}$ reflections are clearly split, as expected for the orthorhombic phase of $KNbO_3$ at room temperature[40]. The splitting persists in KNN. In KNNS, the $(220)_{pc}$ and $(222)_{pc}$ reflections appear as single, broadened peaks, and the splitting of $(400)_{pc}$ is much reduced (Figs. 1a–c). This indicates a smaller orthorhombic distortion, as reported for Sb-modified KNN[16].

Rietveld refinement of time-of-flight neutron diffraction data (Fig. S2 and Tables S1–S3) shows that all three patterns can be described satisfactorily by a single orthorhombic *Bmm*2 model, so a single-phase description is adequate at the level of the average structure. For KNNS, Sb substitution shifts the orthorhombic–tetragonal transition temperature ($T_{O–T}$) towards room temperature[13], so a minor tetragonal fraction cannot be excluded from these data. Notably, the refined isotropic displacement parameter of the A-site increases from KN to KNN and KNNS (Tables S1–S3). This is a first indication, already in the average structure, of growing A-site disorder.

The electromechanical response, by contrast, changes markedly (Figs. 1d, e). The small-signal $d_{33}$ rises from ~47 pC/N (KN) to ~120 pC/N (KNN) and ~400 pC/N (KNNS). Under unipolar fields of 6 kV/mm, KN and KNN reach similar maximum strains of ~0.08% (large-signal coefficient $d_{33}^*$ ≈ 130 pm/V), whereas KNNS reaches ~0.23% ($d_{33}^*$ ≈ 390 pm/V) with clearly smaller strain hysteresis. The step from KN to KNN therefore mainly raises the small-signal response, whereas Sb substitution enhances both the small- and large-signal responses. Because the three compositions share the same average structural model, the average structure alone cannot explain these differences. Part of the enhancement in KNNS is expected from the proximity of $T_{O–T}$ to room temperature, i.e., from a PPB[13,19]. The following sections examine how these differences appear on the local scale.

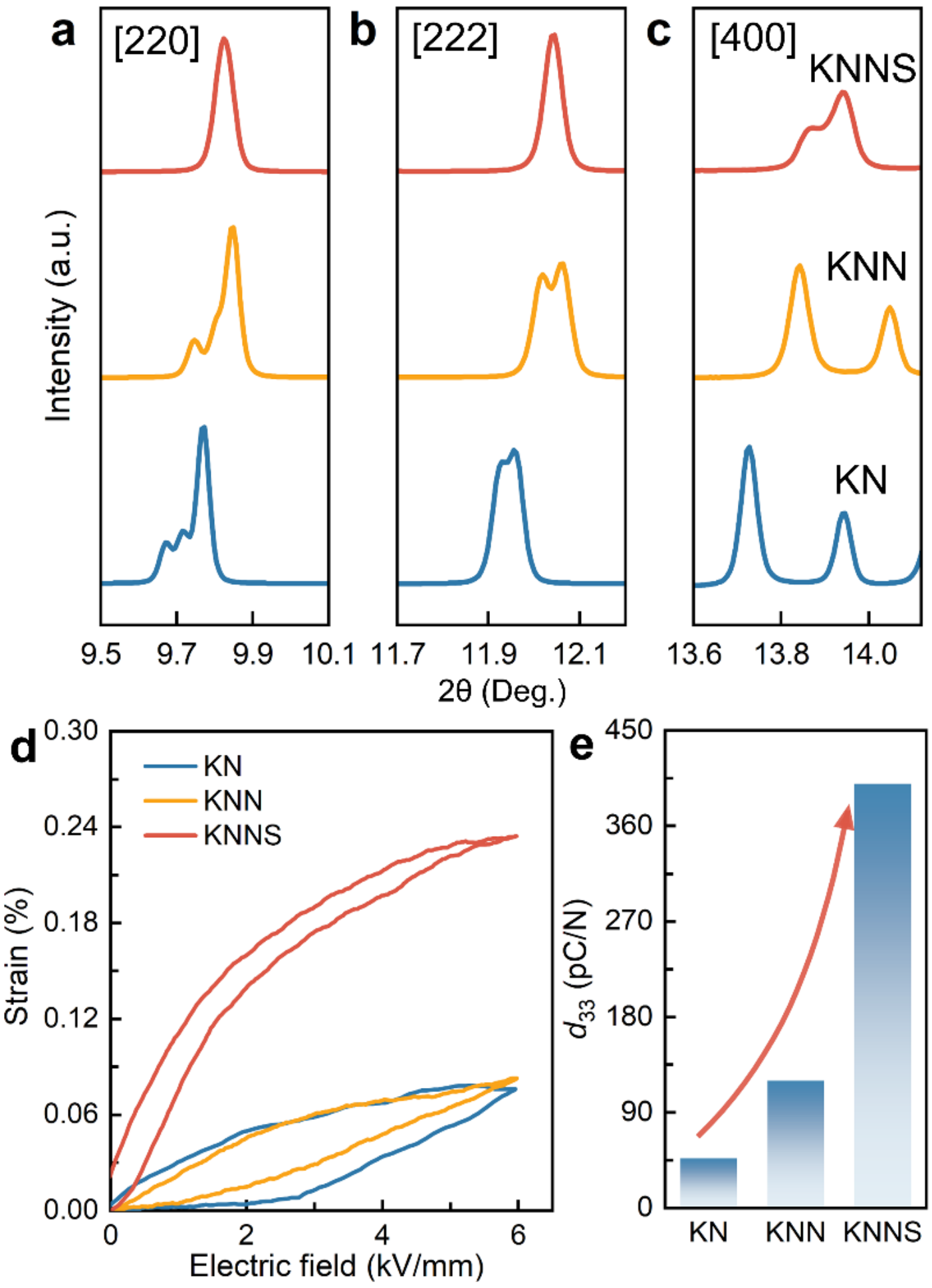

**Fig. 1 Average structure and electromechanical properties of KN, KNN and KNNS ceramics.** **a–c** Synchrotron X-ray diffraction profiles around the $(220)_{pc}$, $(222)_{pc}$ and $(400)_{pc}$ reflections, respectively. **d** Unipolar strain–electric field ($S$–$E$) curves measured up to 6 kV/mm. **e** Small-signal piezoelectric coefficient $d_{33}$.

## *2.2 Domain morphology and projected polar displacements*

TEM images show well-defined stripe domains about 200 nm wide in KN, irregular domain contrast in KNN and highly fragmented contrast in KNNS, in which individual domains cannot be resolved at this magnification (Figs. 2a–c). This domain refinement implies a higher density of domain walls, which can contribute extrinsically to the piezoelectric response[41]. The Mn additive may also affect domain-wall configuration and mobility, so the domain morphology reflects both the host composition and the dopant. Inverse fast Fourier transform (IFFT) images obtained from high-resolution TEM (HR-TEM) micrographs (Fig. S3) highlight local variations in the lattice fringes (Figs. 2d–f). KN shows largely uniform contrast and KNN occasional variations, whereas KNNS shows abrupt contrast changes on a length scale of a few nanometres. These changes indicate nanoscale structural heterogeneity, that is, local variations in lattice distortion or orientation. Because IFFT contrast can also be affected by thickness variations and by surface damage from ion milling, we do not identify these regions as polar nanoregions on the basis of these images alone.

To probe polar displacements directly, HAADF-STEM images were recorded along $[001]_{pc}$, and the positions of the A- and B-site columns were determined by two-dimensional Gaussian fitting[42]. For each A-site column we mapped its displacement relative to the centre of the four neighbouring B-site columns (Figs. 2g–i). These maps show the projected cation displacement in the $(001)_{pc}$ plane; neither the out-of-plane component nor the oxygen positions can be determined in this geometry. In KN (Fig. 2g), the projected A-site displacements are uniform in magnitude and largely parallel to one in-plane $\langle 110 \rangle_{pc}$ direction, consistent with the $\langle 110 \rangle_{pc}$ polarization of the orthorhombic phase. In KNN and KNNS (Figs. 2h, i), the displacement directions vary more strongly, and the regions of coherent displacement (boxed) are noticeably smaller in KNNS than in KNN. Sb substitution therefore shortens the length scale over which polar displacements are correlated. A shorter polar correlation length is expected to ease polarization rotation[22,43] and is consistent with the lower strain hysteresis of KNNS. Because these maps sample a thin specimen in a single projection, we used neutron total scattering and RMC modelling to quantify the three-dimensional displacement distributions in the bulk.

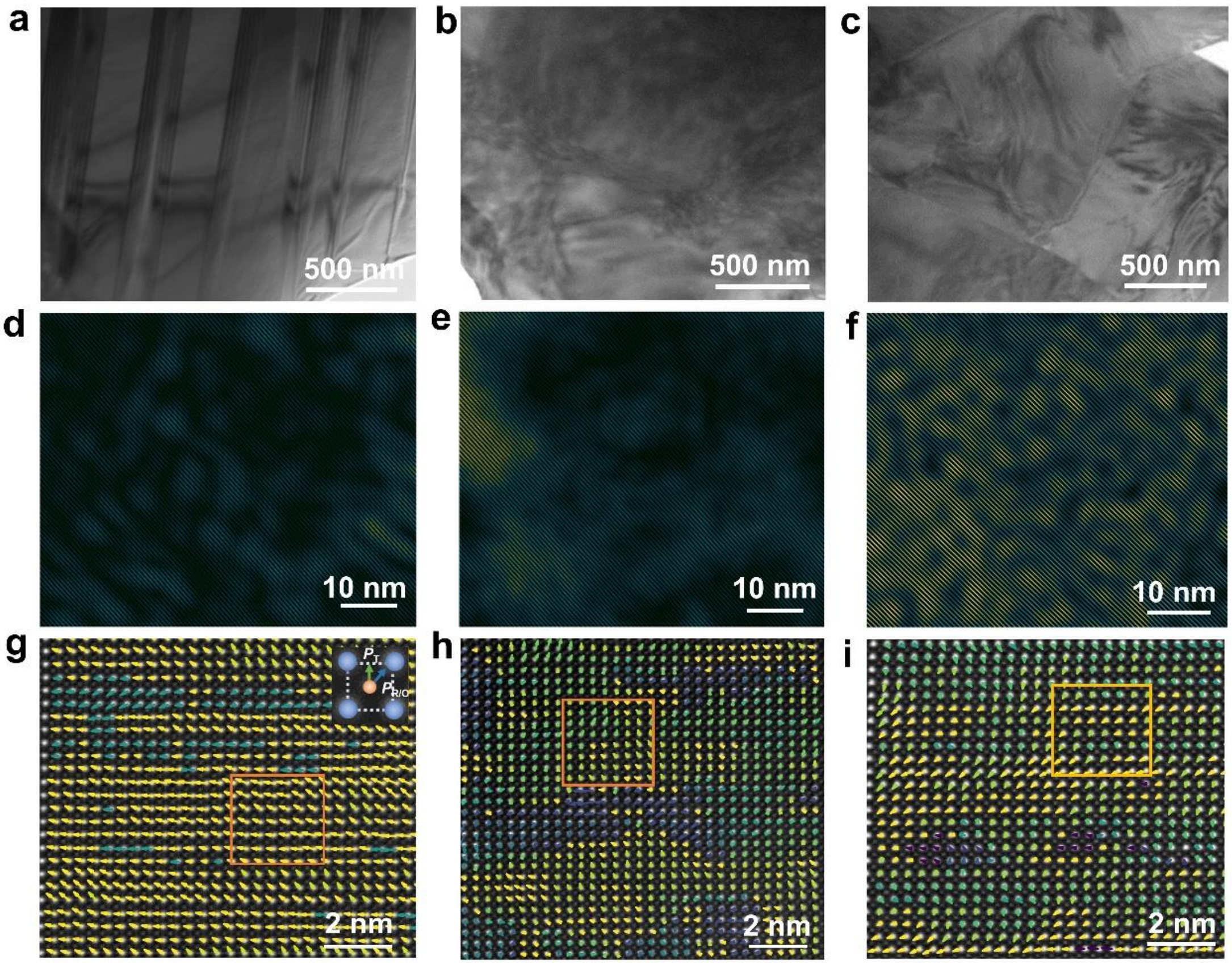

**Fig. 2 Domain morphology and projected polar displacements in KN, KNN and KNNS.** **a–c** TEM images showing the domain morphology. **d–f** IFFT images obtained from HR-TEM micrographs,

highlighting local variations in the lattice fringes. KNNS shows abrupt contrast changes on a scale of a few nanometres, whereas KN shows largely uniform contrast. **g**–**i** Atomic-resolution HAADF-STEM images along $[001]_{pc}$ with overlaid projected A-site displacement vectors, measured relative to the four neighbouring B-site columns. Arrow colours denote the displacement direction; boxes mark representative regions of coherent displacement.

### *2.3 Local bonding environments from neutron total scattering*

In perovskite ferroelectrics, the spontaneous polarization arises from displacements of the A-site cations within their 12-fold oxygen cages ($AO_{12}$) and of the B-site cations within their $BO_6$ octahedra[6]. Fig. 3a shows the low-$r$ region of the experimental neutron PDF. The peaks between 1.7 and 2.3 Å arise from B–O pairs. For KN, the B–O peak is clearly bimodal, reflecting the off-centring of Nb within the $NbO_6$ octahedra and the resulting short and long Nb–O bonds[5,40]. With Na and Sb incorporation, the two components become less distinct and move closer together, indicating a smaller or more variable octahedral distortion. The peak at ~2.8 Å contains contributions from both A–O pairs and nearest-neighbour O–O pairs ($\approx a_{pc}/\sqrt{2}$), which carry a large weight in the neutron PDF. Its position changes little with composition, whereas its height decreases from KN to KNNS. This is consistent with a broadening of the A–O and/or O–O distance distributions; the RMC partial PDFs below are used to separate the two contributions.

RMC refinements were carried out with RMCProfile[23], fitting the real-space $G(r)$, the reciprocal-space $S(Q)$ and the Bragg profile simultaneously. Supercells of approximately $80 \times 80 \times 80$ Å$^3$ were built from the refined average structures, and four independent runs were performed for each composition (see Supporting Information for details). The fits reproduce the experimental data well for all three compositions (Fig. 3b and Fig. S4). The resulting configurations (Fig. 3c) are statistically representative atomistic models, from which we extracted bond-length distributions, partial PDFs $g_{ij}(r)$ and displacement vectors. Two properties of these models need to be kept in mind. First, each configuration is an instantaneous snapshot at room temperature and therefore contains both static displacements and thermal vibrations. Second, Na and K have almost identical coherent neutron scattering lengths (3.63 and 3.67 fm), and the contrast between Nb (7.05 fm) and Sb (5.57 fm) is small[44]. The neutron data therefore constrain the A-site essentially as an average (K,Na) site, and element-specific differences between K and Na in the models are shaped by the RMC constraints as well as by the data. We therefore focus on trends common to the compositions and on site-averaged quantities, and we compare element-specific results with earlier work that used X-ray and EXAFS data[34].

The Nb–O partial PDFs (Fig. 3d) confirm the strong off-centring of Nb in KN, which produces a broad, bimodal distribution of Nb–O distances. In KNN and KNNS the two components are less distinct, and the Nb–O distributions of these two compositions are similar to each other. The magnitude of Nb off-centring therefore changes only modestly between KNN and KNNS; as shown below, the main difference between them lies in the direction of the Nb displacements.

The K–O partial PDF broadens progressively from KN to KNN and KNNS (Fig. 3e), indicating an increasingly distorted K environment in the mixed (K,Na) sublattice. The Na–O partial PDFs of KNN and KNNS are nearly identical (Fig. 3f). Their mean distance (~2.8 Å) is similar to that of K–O, but the distribution is broader and extends to shorter distances, with a weak feature near 2.2 Å. Because this feature lies close to the shortest Na–O distance allowed in the model, it should be interpreted with caution. A broader Na–O distribution with short Na–O contacts implies that Na is more strongly off-centred than K. This is chemically reasonable, because the smaller $Na^+$ ion occupies an $AO_{12}$ cage whose size is set largely by the larger $K^+$ neighbours, and it agrees with the combined neutron/X-ray/EXAFS analysis of KNN[34]. Taken together, the partial PDFs show a progressively more disordered A-sublattice from KN to KNNS, whereas the magnitude of Nb off-centring decreases only slightly upon Na and Sb substitution.

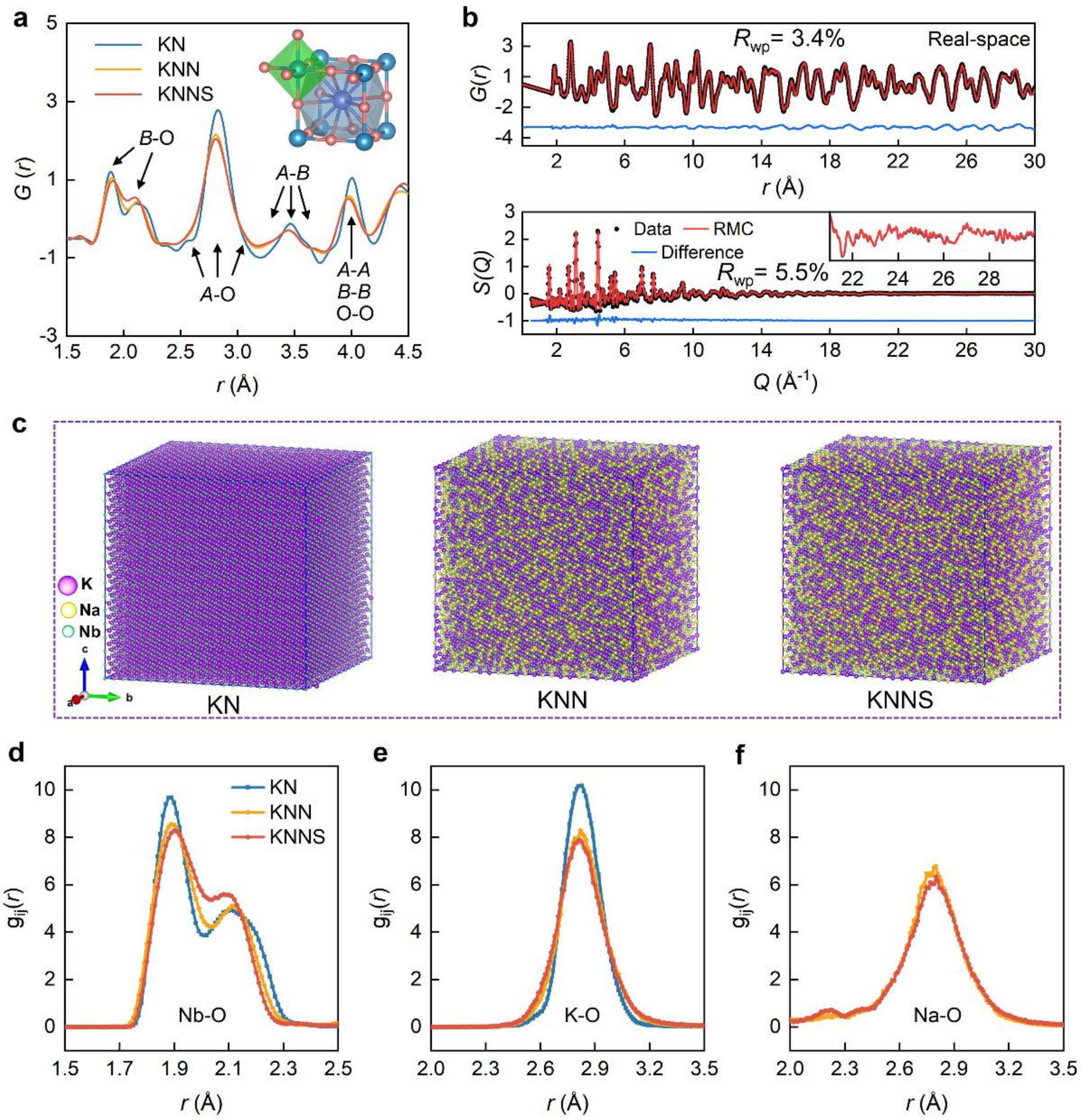

**Fig. 3 Local A–O and B–O coordination in KN, KNN and KNNS.** **a** Experimental neutron PDFs $G(r)$ in the low-$r$ region. Peaks are labelled by their main contributions: B–O (1.7–2.3 Å, split), A–O overlapping with O–O (~2.8 Å), A–B (~3.5 Å) and A–A/B–B/O–O (~4.0 Å). Inset: perovskite unit with the $BO_6$ octahedron and the $AO_{12}$ cage. **b** RMC fits to the experimental $G(r)$ and $S(Q)$ of KN (fits for KNN and KNNS are shown in Fig. S4). **c** Representative RMC supercell. **d–f** Nb–O, K–O and Na–O partial PDFs extracted from the RMC configurations.

### *2.4 Site-resolved polar displacements*

The polar displacement vector $D$ of each cation was obtained as its displacement from the centroid of its coordinating oxygen cage. Stereographic projections of $D$ along $[001]_{pc}$ are shown in Figs. 4b–i; Fig. 4a marks the tetragonal ($[001]_{pc}$), orthorhombic ($[011]_{pc}$) and rhombohedral ($[111]_{pc}$) directions. A-site displacements are broadly distributed in all compositions. $D_{Na}$ in KNN and KNNS shows comparably diffuse distributions (Figs. 4b,c), and $D_K$ in KNN and KNNS looks similar (Figs. 4e,f). Even in KN, where K is the only A-site cation, $D_K$ is broadly distributed (Fig. 4d). K is weakly bound in its large cage and the configurations include thermal motion, so part of this spread reflects room-temperature vibrations rather than static disorder (see below). In contrast, $D_{Nb}$ in KN is tightly clustered near $[011]_{pc}$ (Fig. 4g), as expected for the well-ordered off-centring of Nb in orthorhombic $KNbO_3$. In KNN, $D_{Nb}$ remains confined to a single region with a slightly larger spread (Fig. 4h), consistent with the similar Nb–O partial PDFs of KN and KNN. In KNNS, however, $D_{Nb}$ spreads over a wide angular range, similar to the A-site cations (Fig. 4i). The orientational disorder therefore increases progressively with composition, in agreement with the HAADF-STEM observations, and in KNNS it extends to the B-sublattice.

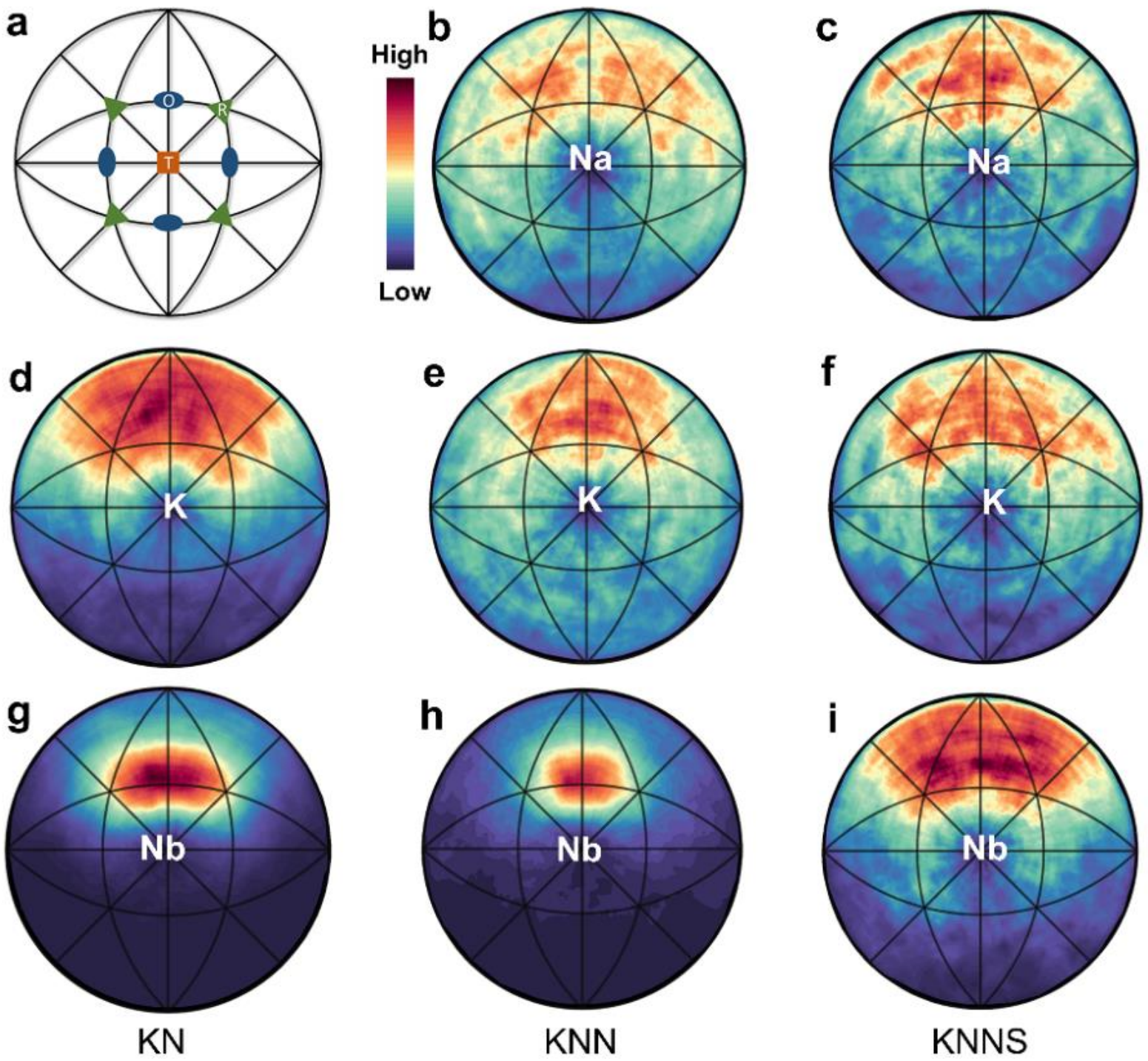

**Fig. 4 Stereographic projections of site-resolved polar displacement vectors $D$ in KN, KNN and KNNS, viewed along $[001]_{pc}$.** **a** Key to the projection; T, O and R mark the tetragonal $[001]_{pc}$, orthorhombic $[011]_{pc}$ and rhombohedral $[111]_{pc}$ directions. **b**, **c** $D_{Na}$ in KNN and KNNS. **d–f** $D_K$ in KN, KNN and KNNS. **g–i** $D_{Nb}$ in KN, KNN and KNNS.

To quantify these distributions, we use the mean displacement magnitude $\langle|D|\rangle$ (averaged over all atoms of a given species), its standard deviation $\sigma|D|$, and the orientational order parameter $S = 1.5\langle\cos^2\theta\rangle - 0.5$, where $\theta$ is the angle between an individual displacement vector and the mean displacement direction of the supercell[6,29,45] (Fig. S5). Following Yao et al.[30], we express the orientational spread as the disorder parameter $\xi = 1 - S$, so that $\xi = 0$ corresponds to perfectly aligned displacements and $\xi = 1$ to fully random orientations. Because $S$ depends on $\cos^2\theta$, it does not distinguish a vector from its reverse. $\xi$ therefore measures the angular spread of the displacement axes and is best read together with the stereographic projections.

$\langle|D_A|\rangle$ increases with composition for both A-site species (Fig. 5a): for K from ~0.12 Å in KN to ~0.17 Å in KNNS, and for Na from ~0.23 Å in KNN to ~0.27 Å in KNNS. The corresponding magnitude distributions also broaden (Fig. 5b). $\sigma|D_{Na}|$ is the largest (~0.13 Å in KNN and ~0.16 Å in KNNS), whereas $\sigma|D_K|$ increases from ~0.05 Å in KN to ~0.08 Å in KNN and is ~0.07 Å in KNNS. The A-site cations, particularly Na, are therefore displaced further from their cage centres and over a wider range of amplitudes, consistent with the broadened K–O and Na–O partial PDFs. $\xi$ is close to 1 for Na in both KNN and KNNS and increases from 0.85 to 0.94 for K from KN to KNNS (Fig. 5c). The large $\xi_K$ even in KN must be read in the context of thermal motion. The refined isotropic displacement parameter of K in KN ($U_{iso} \approx 0.005$ Å$^2$, Table S1) corresponds to a three-dimensional root-mean-square displacement of ~0.12 Å, comparable to $\langle|D_K|\rangle$. The absolute A-site $\xi$ values therefore include a substantial dynamic contribution, and the composition trends are more informative than the absolute values.

For Nb, $\langle|D_{Nb}|\rangle$ is nearly unchanged from KN to KNN (~0.21 Å) and decreases slightly in KNNS (~0.20 Å), and $\sigma|D_{Nb}|$ remains small (~0.06–0.08 Å) in all three compositions. The amplitude of Nb off-centring is thus nearly uniform. In contrast, $\xi_{Nb}$ rises sharply in KNNS (Fig. 5c). The increased disorder of Nb is therefore almost entirely orientational: Nb remains off-centred by a similar amount, but its displacement direction varies much more from cell to cell. The small reduction of $\langle|D_{Nb}|\rangle$ is consistent with the partial replacement of $Nb^{5+}$ by $Sb^{5+}$, which is slightly smaller (0.60 vs 0.64 Å)[46] and forms more covalent bonds with oxygen; both factors reduce the tendency of the octahedral cation to off-centre. The large orientational spread, however, is more naturally explained by the proximity of KNNS to $T_{O–T}$, where orthorhombic and tetragonal displacement directions are close in energy, together with the random local fields introduced by Sb and by the mixed A-site.

To examine how the local A-site chemistry affects Nb, $D_{Nb}$ was evaluated separately for unit cells ($[A_8BO_6]$ clusters) with different numbers of Na neighbours (Fig. 5d). In both KNN and KNNS, $\langle|D_{Nb}|\rangle$ increases with the number of Na neighbours, from ~0.20 to ~0.23 Å in KNN and from ~0.17 to ~0.24 Å in KNNS. This trend agrees with the finding of Levin et al., obtained with X-ray and EXAFS constraints, that off-centred Na promotes off-centring of the neighbouring Nb[34]. Because the K/Na distinction in our models is only weakly constrained by the neutron data, we regard this result as consistent with, rather than independent of, that earlier work.

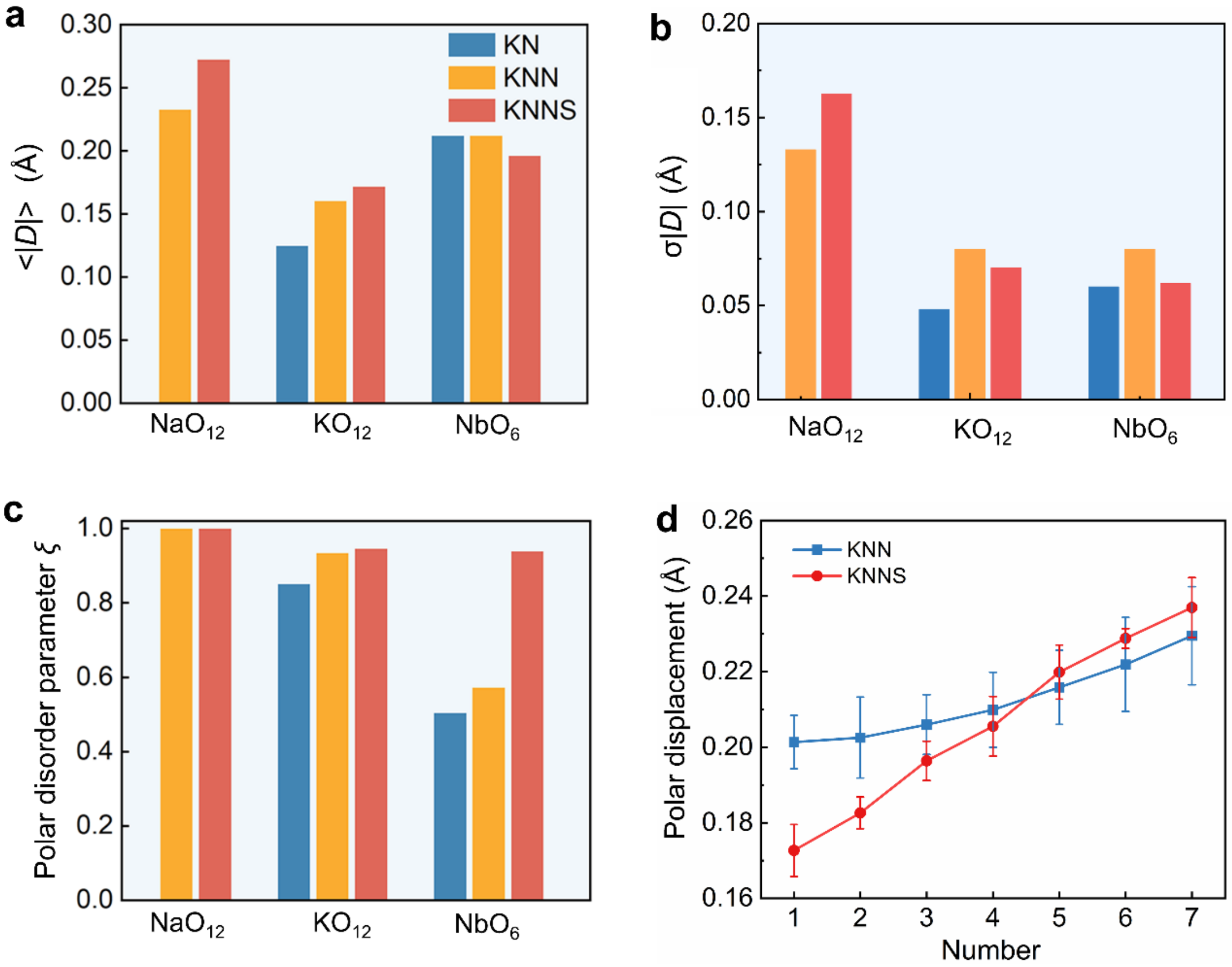

**Fig. 5 Magnitude and orientational disorder of site-resolved polar displacements.** **a** Mean displacement magnitude $\langle|D|\rangle$ for Na, K and Nb. **b** Standard deviation $\sigma|D|$ of the displacement magnitude. **c** Orientational disorder parameter $\xi = 1 - S$. **d** $\langle|D_{\mathrm{Nb}}|\rangle$ in $[Na_xK_{8-x}BO_6]$ clusters as a function of the number of Na neighbours $x$.

### *2.5 Local polarization and its relation to piezoelectricity*

Local polarization vectors $P$ were calculated for each perovskite unit cell from the cation displacements relative to the oxygen-cage centres, using nominal ionic charges (Eq. S3)[6]. Weighting by charge shows that the B-site dominates the local polarization even though Na is displaced further. With nominal charges, $Z\cdot\langle|D|\rangle \approx 5 \times 0.20 \approx 1.0\ e\cdot$Å for Nb, compared with $\approx 1 \times 0.27 \approx 0.27\ e\cdot$Å for Na. The dominance of Nb would be even stronger with the anomalous Born effective charges of niobates ($Z^*_{\mathrm{Nb}} \approx 9$)[47]. The orientation of $P$ is therefore expected to follow that of $D_{\mathrm{Nb}}$ closely, as observed below.

Stereographic projections of $P$ along $[001]_{\mathrm{pc}}$ and $[010]_{\mathrm{pc}}$ are shown in Fig. 6a. In KN and KNN, $P$ is concentrated around $[011]_{\mathrm{pc}}$ with only a slight spread, consistent with the orthorhombic average structure. In KNNS, $P$ is distributed much more broadly, and the distribution of angles between $P$ and $[001]_{\mathrm{pc}}$ is correspondingly wider (Fig. S6). The mean magnitude $\langle|P|\rangle$ is similar in all three compositions (24.8 μC/$cm^2$ for KN, 27.5 μC/$cm^2$ for KNN and ~26 μC/$cm^2$ for KNNS; Fig. 6b), and its distribution is broader in KNNS (Fig. S7). These magnitudes are physically reasonable. Note, however, that $\langle|P|\rangle$ averages the magnitudes of local vectors and is not directly comparable to the macroscopic polarization, which corresponds to the vector average. The small differences in $\langle|P|\rangle$ between the compositions are comparable to the expected model uncertainty and are not interpreted further.

In contrast to the magnitude, the orientational disorder of $P$ changes strongly. $\xi_{\mathrm{P}}$ increases from 0.49 (KN) to 0.54 (KNN) and 0.87 (KNNS) (Fig. 6c), the same order as $d_{33}$. The modest increase from KN to KNN coincides with a moderate increase in $d_{33}$, whereas the large increase in KNNS accompanies the largest gains in both $d_{33}$ and $d_{33}^{*}$. Comparing Figs. 5c and 6c, the jump in $\xi_{\mathrm{P}}$ in KNNS follows the jump in $\xi_{\mathrm{Nb}}$, whereas the A-site disorder is already high in KNN. Orientational disorder of the Nb off-centring is therefore the main local change that distinguishes KNNS from KNN.

A broad distribution of local polarization directions implies that many orientations are close in energy, i.e., a flattened local free-energy landscape. Such a landscape is expected to facilitate polarization rotation and domain-wall motion under an applied field[6,30,43], consistent with the higher $d_{33}$, higher $d_{33}^{*}$ and lower hysteresis of KNNS. For KNNS, this local picture is compatible with, and probably a microscopic expression of, its proximity to the O–T phase boundary, reinforced by the chemical disorder introduced by Sb and by the mixed A-site.

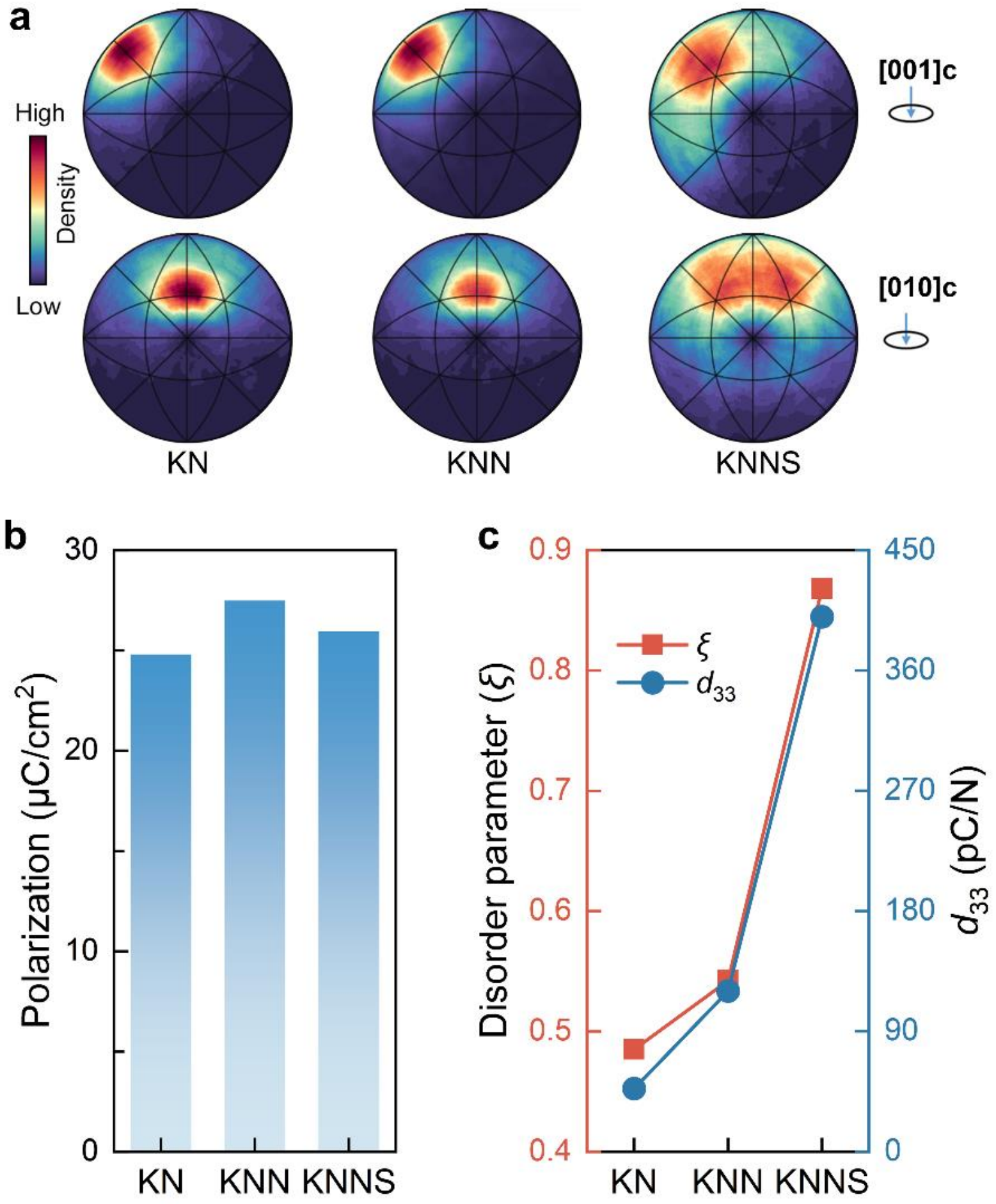

**Fig. 6 Local polarization and piezoelectricity.** **a** Stereographic projections of the unit-cell polarization vectors $P$ along $[001]_{pc}$ and $[010]_{pc}$ for KN, KNN and KNNS. **b** Mean local polarization magnitude $\langle|P|\rangle$. **c** Small-signal $d_{33}$ and orientational disorder parameter $\xi$ of $P$ for the three compositions.

### *2.6 Scope and limitations*

Several factors limit the conclusions that can be drawn. First, the three compositions differ simultaneously in Na content, Sb content and the position of $T_{O–T}$ relative to room temperature. The relation between $\xi$ and $d_{33}$ is therefore a correlation across a composition series and does not by itself separate the contribution of local disorder from that of phase-boundary proximity. Second, the RMC configurations are room-temperature snapshots that include thermal motion, so absolute $\xi$ values contain a dynamic component; differences between compositions measured under identical conditions are more robust than absolute values. Third, because K and Na are nearly indistinguishable for neutrons, the K/Na-resolved results are model-assisted, whereas site-averaged quantities and the Nb-dominated polarization are well constrained. Fourth, the total-scattering measurements were made on unpoled powders, whereas $d_{33}$ refers to poled ceramics, and the Mn additive is not included in the structural models. Co-refinement with X-ray total scattering, temperature-dependent measurements across $T_{O–T}$ and a finer composition series would allow these factors to be separated. Within these limits, our results extend the study of Yao et al.[30], which included KNN and KNNS among 16 compositions, by adding the KN end-member, by resolving the A- and B-site contributions, and by relating the RMC results to domain and atomic-scale microscopy.

## 3. Conclusions

We have examined the average structure, domain morphology and local polar structure of KN, KNN and KNNS ceramics, whose $d_{33}$ increases from ~47 to ~120 and ~400 pC/N. Although all three can be described by the same orthorhombic *Bmm*2 average structure, their local structures differ substantially. (i) Domains are refined from ~200 nm stripes in KN to unresolved nanodomains in KNNS, and projected polar displacements become less coherent. (ii) A-site displacements are strongly disordered in all compositions, with Na displaced further than K, whereas the magnitude of Nb off-centring stays nearly constant (~0.20–0.21 Å). (iii) The key change in KNNS is a sharp increase in the orientational disorder of the Nb displacements. Because Nb dominates the local polarization, this raises the orientational disorder parameter of the unit-cell polarization from 0.49 in KN to 0.87 in KNNS, in the same order as $d_{33}$. These results support orientational disorder of the local polarization, particularly on the B-site, as a useful structural descriptor of piezoelectric performance in KNN-based ceramics, and they identify the B-site as the main target for chemical tuning of local polar disorder in this family.

## Acknowledgments

This work was supported by the National Natural Science Foundation of China (Grant No. 52402141) and the Guangdong Basic and Applied Basic Research Foundation (Grant No. 2025A1515010324). A portion of this research used resources at the Spallation Neutron Source, a DOE Office of Science User Facility operated by Oak Ridge National Laboratory. K.D. acknowledges funding from the Deutsche Forschungsgemeinschaft (DFG, German Research Foundation) through the Heisenberg Programme (DA 2150/3-1).

## Conflict of interest

The authors declare no competing interests.